\PassOptionsToPackage{table}{xcolor}
\documentclass[acmsmall,screen,nonacm]{acmart}

\setcopyright{none}
\acmDOI{}
\usepackage{amsmath}
\usepackage{algorithmic}
\usepackage{graphicx}
\usepackage{textcomp}
\usepackage{multirow}
\usepackage{booktabs}
\usepackage{float}
\usepackage{placeins}
\usepackage{url}
\usepackage{enumitem}
\usepackage[normalem]{ulem}

\definecolor{tablerowblue}{HTML}{E8F0FE}

\begin{document}

\title[QFEA-Bench]{QFEA-Bench: Benchmarking LLM-Based Agents on Repo-Level Quantum Feature Implementation}

\author{Yasai Shi}
\email{shiyasai@buaa.edu.cn}
\author{Xiangxin Meng}
\email{mengxx@buaa.edu.cn}
\author{Dihao Fan}
\email{fandihao@buaa.edu.cn}
\author{Hongwei Yu}
\email{hongweiyu@buaa.edu.cn}
\author{Minghui Chu}
\email{minghuichu@buaa.edu.cn}
\author{Jian~Zhang}
\email{zhangj_cs@buaa.edu.cn}
\author{Tianyu Wo}
\email{woty@buaa.edu.cn}
\author{Xu Wang}
\email{xuwang@buaa.edu.cn}
\affiliation{%
  \institution{Beihang University}
  \city{Beijing}
  \country{China}}
\authorsaddresses{\{shiyasai, mengxx, fandihao, hongweiyu, minghuichu, zhangj\_cs, woty, xuwang\}@buaa.edu.cn}
\renewcommand{\shortauthors}{Shi et al.}

\begin{abstract}
LLM-based coding agents show promise for addressing the growing demand for quantum software features through repository-level implementation. However, datasets and benchmarks for evaluating agents on these tasks remain limited, leaving their capabilities in quantum feature implementation unclear. A central requirement is cross-component quantum semantic preservation: maintaining the physical meaning of quantum quantities across repository components and representation changes. We operationalize this requirement through executable tests of operator semantics, circuit semantics, and application semantics.
To evaluate agents' ability to meet this requirement during feature implementation, we introduce QFEA-Bench, comprising 117 real feature requests from 11 quantum repositories, with reproducible Docker environments and executable tests covering quantum semantics, classical behavior, and interface contracts. Across three agents and five LLMs, the best setting resolves 59.0\% of instances, requiring patches from all three independent agent runs to pass all selected tests. We further examine how resolution relates to task characteristics, finding lower resolved rates for tasks with larger patches and greater dependence on quantum-domain reasoning. 
Analysis of 1,617 annotated test cases from all 117 instances links this difficulty to concrete requirements: quantum-semantic tests have the lowest pooled F2P+P2P pass rates across agents, and tasks with quantum-semantic fail-to-pass tests are resolved less often than those without them (27.0\% versus 52.1\%). 
Among quantum-semantic categories, Application Semantics, which comprises constraints on the correctness of quantum application outputs, has the lowest test pass rates. To understand these failures, we inspect agent-submitted patches for all 38 instances unresolved across all settings and annotate the implementation defects underlying 1,907 failure observations across 280 test cases. Among the audited hard cases, contract implementation is the most frequent root cause across the three main constraint categories. Within Application Semantics, representation conversion ranks second (31.3\%). 
Together with the case studies, this finding highlights a central challenge: translating mathematical results into the quantum representations required by applications while preserving their physical meaning across repository components. QFEA-Bench makes this requirement an explicit focus of repository-level coding-agent evaluation. 
\end{abstract}

\makeatletter
\g@addto@macro\@authorfont{\raggedright}
\makeatother
\maketitle

\section{Introduction}
\label{sec:introduction}

Quantum computing is moving toward practical applications in areas such as chemistry, optimization, and simulation, creating growing demand for features in quantum software~\cite{cerezo2021vqa,cranganore2024hybridworkflows,murillo2024qseroadmap}. Application-oriented repositories meet this demand by building domain-facing functionality on frameworks such as Qiskit, Cirq, and PennyLane~\cite{javadi2024qiskit,cirq,bergholm2018pennylane}. Implementing these features requires developers to satisfy repository contracts while preserving quantum semantics---the physical meaning of quantum quantities across representations and computations~\cite{zappin2024whenquantum,ramalho2025road2030}. LLM-based coding agents have shown promise in repository-level feature implementation~\cite{li2025feabench,zhou2026featurebench} and could help address this development demand. However, their ability to preserve quantum semantics across repository components during feature implementation remains insufficiently evaluated.

Existing benchmarks provide a foundation for evaluating coding agents on development tasks in conventional software repositories~\cite{li2025feabench,zhou2026featurebench,deng2025swebenchpro,zheng2024humanevo,liu2023repobench,wang2024toolgen,wang2024rlcoder,peng2025soleval}. Among those targeting feature implementation, FEA-Bench~\cite{li2025feabench} constructs feature-implementation tasks from pull requests, requiring models to add new components and modify related code, with unit tests supporting verification. FeatureBench~\cite{zhou2026featurebench} evaluates end-to-end feature development through executable tasks extracted using test dependencies; these tasks can span multiple commits and pull requests. These benchmarking efforts have also extended to quantum software, with QuanBench~\cite{guo2025quanbench} providing 44 tasks covering quantum algorithms, state preparation, gate decomposition, and quantum machine learning and assessing generated programs through functional correctness and process fidelity.

Existing benchmarks evaluate repository-level feature implementation and quantum code generation, but two limitations remain for evaluating quantum feature implementation. First, FEA-Bench and FeatureBench evaluate feature implementation, including adding new components and adapting related code across a repository~\cite{li2025feabench,zhou2026featurebench}. These tasks assess coordinated changes, but their results do not establish whether agents can maintain physical equivalence across quantum representations. This requires more than compatible interfaces or locally correct computations: when one component changes an operator's representation, downstream computations must interpret it consistently so that the composed computation still describes the same physical system. Second, QuanBench evaluates quantum-program correctness and semantic equivalence, but its standalone generation tasks do not capture feature integration within existing repositories~\cite{guo2025quanbench}. Implementing quantum features requires combining these capabilities: coordinating changes across repository components while preserving quantum semantics across components.
A concrete feature request in OpenFermion illustrates this gap: updating the normalization convention for Majorana operators while preserving consistency with downstream Hamiltonian computations.\footnote{This request is included as instance ID~4 in QFEA-Bench.} A quantum Hamiltonian specifies a system's energy and can be represented by a matrix for numerical diagonalization. An implementation may return a matrix with the expected type and dimensions, and a standard eigensolver may correctly diagonalize it. However, if the matrix and the downstream computation use inconsistent normalization conventions, the resulting physical energies can be incorrect. Correctness therefore requires more than a valid interface and an accurate numerical routine: the implementation must preserve the meaning of quantum quantities across repository components.

To address these limitations, we construct QFEA-Bench from real issue--PR pairs in application-oriented quantum repositories. We screen GitHub repositories using quantum-related keywords, requiring over 100 stars, over 20 closed issues, and over 200 merged PRs, and mine 671 issue--PR links from 11 repositories selected for their application-oriented scope and reusable quantum functionality, excluding projects primarily focused on generic frameworks or infrastructure. 
We review issues, PR discussions, and code changes to select one-to-one pairs of closed feature requests and merged PRs that implement quantum functionality with relevant tests. For each pair, we build a Docker environment, validate fail-to-pass (F2P) and pass-to-pass (P2P) tests on the base and patched commits, and prepare task specifications with problem statements, requirements, and interfaces. Together with task-quality and scope review, this process yields 117 executable instances. We evaluate 15 settings combining three coding agents with five LLMs; each receives the task specification and base repository.

Our evaluation reveals a substantial capability gap: the best setting, Mini-SWE-Agent with GPT-5.5, resolves 69 of 117 instances (59.0\%), requiring patches from all three independent agent runs to pass all selected tests. To understand this gap, we examine task properties and find lower resolved rates associated with both larger patches and stronger quantum specificity, which describes a task's dependence on quantum-domain reasoning. We then examine what the selected tests check, using all 1,617 selected test cases, annotated as classical semantics, interface, or quantum semantics. Quantum-semantic tests have the lowest pooled F2P+P2P pass rates across all three agents, and instances with quantum-semantic F2P tests are resolved less often than those without them (27.0\% versus 52.1\%). This instance-level gap persists within patch-size and test-count groups and after excluding the largest repository. Within quantum semantics, Application Semantics has the lowest test pass rate for all three agents. To investigate the defects underlying these failures, we audit 280 test cases with observed failures from the 38 instances unresolved across all settings after evaluation-resource checks. Within this audit, contract implementation is a leading root cause across constraint categories, while representation conversion is the second most frequent cause of quantum-semantic failure observations (31.3\%) and Application Semantics failures (31.3\%). This connects the hardest subcategory to failures in translating quantum quantities between representations. Two case studies illustrate these root causes: one implementation accepts an invalid quantum symmetry sector, while another changes Majorana normalization without adjusting the downstream energy computation.

Together, these findings illustrate how QFEA-Bench complements existing coding-agent evaluation by examining cross-component quantum semantic preservation.

\noindent\textbf{Contributions.} This paper makes the following contributions:
\begin{itemize}[leftmargin=0.9em, labelsep=0.3em, itemsep=0pt, topsep=2pt]
      \item \textbf{An executable benchmark for quantum feature implementation:}
            QFEA-Bench provides 117 real issue--PR instances from 11 repositories, with task specifications, Docker environments, and F2P/P2P tests.

      \item \textbf{A systematic evaluation of coding agents:}
            We evaluate 15 agent--LLM settings, measuring resolution and efficiency and relating task solvability to patch size and quantum specificity.

      \item \textbf{A test-based analysis of quantum-semantic requirements:}
            Using 1,617 annotated test cases from 117 instances, we connect quantum-semantic requirements to lower test pass rates and instance resolution rates.

      \item \textbf{A root-cause analysis of implementation failures:}
            We analyze 1,907 failure observations across 280 test cases and identify representation conversion as a frequent root cause within quantum semantics, including Application Semantics.
\end{itemize}
\textbf{Paper Organization.}
Section~\ref{sec:background} introduces the background. Section~\ref{sec:related-work} reviews related work. Section~\ref{sec:qfea-bench} presents the construction and characteristics of QFEA-Bench. Section~\ref{sec:experimental-design} describes the experimental design. Section~\ref{sec:evaluation-results} reports the evaluation results. Section~\ref{sec:future-work} outlines future research directions.   Section~\ref{sec:threats} discusses threats to validity, and Section~\ref{sec:conclusion} concludes the paper.

\section{Background}
\label{sec:background}

\subsection{Quantum Computing Basics}

Quantum computing represents information with qubits, whose states are linear combinations of computational basis states weighted by complex amplitudes~\cite{nielsen2010quantum}:
\begin{equation}
|\psi\rangle = \alpha |0\rangle + \beta |1\rangle,\quad |\alpha|^2 + |\beta|^2 = 1.
\end{equation}
Quantum software encodes these states and the operations acting on them using mathematical representations. Correct implementations must preserve their quantum meaning through operator algebra, matrix representations, and transformations between quantum objects.

These semantic requirements arise in two connected abstractions commonly used in quantum software. First, quantum objects, such as operators, Hamiltonians, tensors, and models, describe physical systems or encode problem models. For example, a chemistry task may be represented as a fermionic Hamiltonian and mapped to a qubit operator, while an optimization task may use an Ising or QUBO model~\cite{omalley2016vqe,farhi2014qaoa}. Their correctness depends on representation conventions such as basis ordering, coefficient semantics, operator algebra, and mappings to qubit-level forms. Second, quantum circuits provide the executable form of these objects, algorithms, or models. In many workflows, a circuit is constructed or parameterized from the preceding representation, and its outputs are used by downstream application code. For example, quantum machine learning often places a parameterized circuit inside an optimization loop that binds inputs, updates parameters, and evaluates model outputs~\cite{bergholm2018pennylane,cerezo2021vqa}.

\subsection{LLM-Based Repo-Level Coding Systems}
\label{sec:repo-level-coding-agents}

Repo-level tasks provide a realistic development context for automated software engineering, including repository-level bug fixing and feature implementation. They evaluate whether a system can address a real issue within an existing repository, rather than generate an isolated function. The central challenge is therefore to identify enough task-relevant repository context to produce a correct patch without overwhelming the model with irrelevant code. Existing repo-level coding systems address this challenge in two common ways.

\noindent\textbf{1) Retrieval-based systems.} These systems treat context construction as a separate step before patch generation. They first identify files, classes, functions, or code snippets that are likely to be relevant to the task, and then generate a patch from this narrowed context. This design reduces the amount of repository content exposed to the model and makes the generation stage more focused, as in Agentless~\cite{xia2024agentless} and AutoCodeRover~\cite{zhang2024autocoderover}.

\noindent\textbf{2) Interactive tool-use systems.} These systems expose repository tools to the model and let it build context through interaction. The model can inspect files, search the codebase, run commands, execute tests, and revise its patch based on observed feedback. This design supports iterative exploration and validation in realistic development environments, as in Mini-SWE-Agent~\cite{lieret2025minisweagent} or OpenHands~\cite{wang2024openhands}.
In the remainder of the paper, we use \emph{agent system} to denote an LLM-based repo-level coding system that combines a language model with tools or workflows for inspecting a repository, editing code, and submitting a patch.

\section{Related Work}
\label{sec:related-work}

\subsection{Classical Repo-Level Feature-Implementation Benchmarks}

The rapid development of repository-level coding agents has spurred many new benchmarks~\cite{yang2025swesmith,jiang2025doc2featbench,duston2025ainsteinbench}.  
FEA-Bench~\cite{li2025feabench} targets repository-level feature implementation, collecting 1,401 tasks from 83 GitHub repositories, and shows that feature implementation is substantially harder than conventional repository-level code generation because models must both add new components and edit existing ones consistently. FeatureBench~\cite{zhou2026featurebench} focuses on complex feature development, containing 200 feature-oriented tasks from 24 open-source repositories; its evaluation shows that even strong agentic models remain far from saturating end-to-end feature development. Rust-SWE-bench~\cite{xiang2026rustswebench} targets repository-level issue resolution in the Rust ecosystem, with 500 real-world tasks from 34 Rust repositories, and finds that agents are constrained by repository-wide structure understanding and Rust's type and trait semantics. SWE-bench Pro~\cite{deng2025swebenchpro} releases 731 public instances and introduces a structured task specification with problem statement, requirement, and interface fields to make complex tasks more resolvable. Together, these benchmarks establish repo-level feature implementation as an important and difficult setting for coding agents: even strong agents solve only a limited portion of realistic tasks, indicating that this direction remains far from saturated. Their difficulty, however, is still primarily framed around classical software-engineering challenges such as code localization and multi-file edits. They leave limited coverage of quantum-semantic requirements checked by QFEA-Bench, such as normalization consistency, operator mappings, and cross-component representation invariants.

\subsection{Quantum Software Datasets and Benchmarks}

Quantum-software datasets and benchmarks mainly fall into two lines. The first line studies bugs and developer issues in quantum programs and platforms~\cite{pham2026qbuglm}. Bugs4Q~\cite{zhao2021bugs4q} curates 36 real, manually validated Qiskit bugs with reproducing tests, supporting controlled studies of quantum-program testing and debugging. Paltenghi and Pradel~\cite{paltenghi2022bugs} empirically study 223 bugs from 18 quantum computing platforms, showing that many failures are quantum failures and often arise in components that represent, compile, or optimize quantum abstractions. Zappin et al.~\cite{zappin2024whenquantum} analyze 531 hybrid quantum-classical issues discussed in developer forums, revealing recurring obstacles faced by developers of hybrid applications. Together, these studies uncover quantum-software bugs and developer issues, providing empirical evidence for understanding quantum software engineering practice. The second line evaluates quantum code generation. QuanBench~\cite{guo2025quanbench} focuses on standalone quantum programming tasks, with 44 tasks covering quantum algorithms, state preparation, gate decomposition, and quantum machine learning. It evaluates functional correctness and quantum semantic equivalence, using process fidelity to assess the latter. This provides an important foundation for studying LLMs on quantum programming. QFEA-Bench complements this setting by evaluating quantum feature implementation within existing repositories, where agents must localize and edit code, integrate new functionality with existing interfaces and quantum representations, and satisfy feature and regression tests.

\begin{figure}[t]
\centering
\includegraphics[width=0.8\columnwidth]{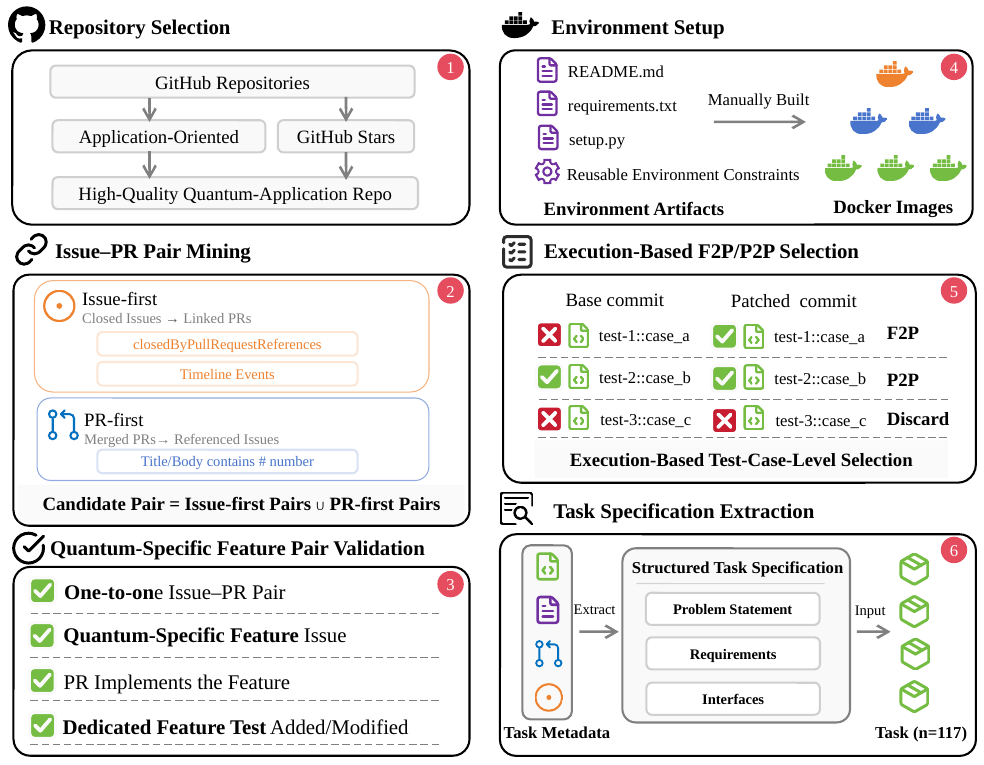}
\caption{Overview of the QFEA-Bench construction pipeline.}
\Description{Six stages take selected quantum repositories through issue--PR mining, manual feature-pair validation, environment setup, executable test selection, and task specification extraction.}
\label{fig:qfea-construction-pipeline}
\end{figure}

\section{QFEA-Bench}
\label{sec:qfea-bench}

Section~\ref{sec:qfea-construction} describes benchmark construction; Section~\ref{sec:qfea-characteristics} summarizes benchmark characteristics.

\subsection{Benchmark Construction}
\label{sec:qfea-construction}

As depicted in Figure~\ref{fig:qfea-construction-pipeline}, the construction pipeline of QFEA-Bench consists of six steps, namely, (1) Repository Selection; (2) Issue--PR Pair Mining; (3) Quantum Feature Pair Validation; (4) Environment Setup; (5) Execution-Based F2P/P2P Selection; and (6) Task Specification Extraction.

\textbf{1) Repository Selection.}
We search GitHub on September~30, 2026, for non-fork repositories with ``quantum'' in their name or description, more than 100 stars, more than 20 closed issues, and more than 200 merged PRs, then apply five keyword queries covering quantum computing, chemistry, machine learning, optimization, and finance. From the resulting 69 candidates, we select 11 repositories providing reusable quantum-application functionality, excluding projects primarily offering generic frameworks, infrastructure, or non-application content and assessing mixed projects by their application modules.

\textbf{2) Issue--PR Pair Mining.}
We mine issue--PR links from both issue and PR views. Since later stages manually screen the candidates, this step prioritizes recall and keeps all potentially relevant links. In the issue-first view, we enumerate closed issues and recover linked PRs from GitHub's structured closing relation and issue timeline events, such as referenced and closed events. In the PR-first view, we scan merged PR titles and descriptions for \texttt{\#}-style issue references. We then take the union of the two sets and de-duplicate exact links, yielding 671 candidate links.

\textbf{3) Quantum Feature Pair Validation.}
We manually validate the mined candidates, requiring closed issues and merged PRs. For each candidate, we inspect the issue content, PR discussion, and changed files. To ensure annotation consistency, three authors independently annotate the candidate pairs using the same validation rubric. We first require that (a) the PR implements a feature requested by the issue, rather than a bugfix or refactoring task. We then check three additional conditions: (b) the pair has a one-to-one issue--PR relation, ensuring issue--PR semantic alignment. We exclude PRs that combine independent tasks when their source-code and test changes cannot be clearly attributed to the target request; (c) the feature introduces quantum functionality, such as quantum operators or circuits, rather than documentation or generic engineering behavior; and (d) the PR adds or modifies tests that exercise the implemented quantum feature. The feature-pair annotations achieve a Fleiss' kappa~\cite{fleiss1971kappa} of 0.85, indicating strong agreement on pair validation. After discussing and resolving disagreements, we retain 126 pairs for environment reconstruction and executable-test validation.

\textbf{4) Environment Setup.}
For each retained feature pair, we reconstruct a Docker-based execution environment from the historical repository state. We pin the base and patched commits, infer Python and package constraints from project metadata and setup files, and reuse one image for both commits when the same Python and package versions satisfy both commits. When modern packages break historical tests, we fall back to validated legacy constraints; for example, several OpenFermion samples require Python~3.6 with pins such as \texttt{numpy<1.20} and \texttt{pytest<7}, because newer packages removed legacy APIs or changed test collection behavior.

To prevent agent systems from obtaining benchmark answers through unintended channels~\cite{matton2024leakage,jain2024livecodebench,li2024evocodebench,badertdinov2025swerebench,adamenko2025swemera}, we impose two isolation constraints during Docker construction. First, to prevent agent systems from retrieving answers or patched tests from the Internet, the containers used by agent systems and evaluators are run without network access, and common online installation or remote-query paths are blocked during agent execution. Second, to prevent answer recovery through Git history, the agent image keeps only base repository history, while patched history and evaluator metadata are hidden.

\begin{figure}[!t]
\centering
\includegraphics[width=0.8\columnwidth]{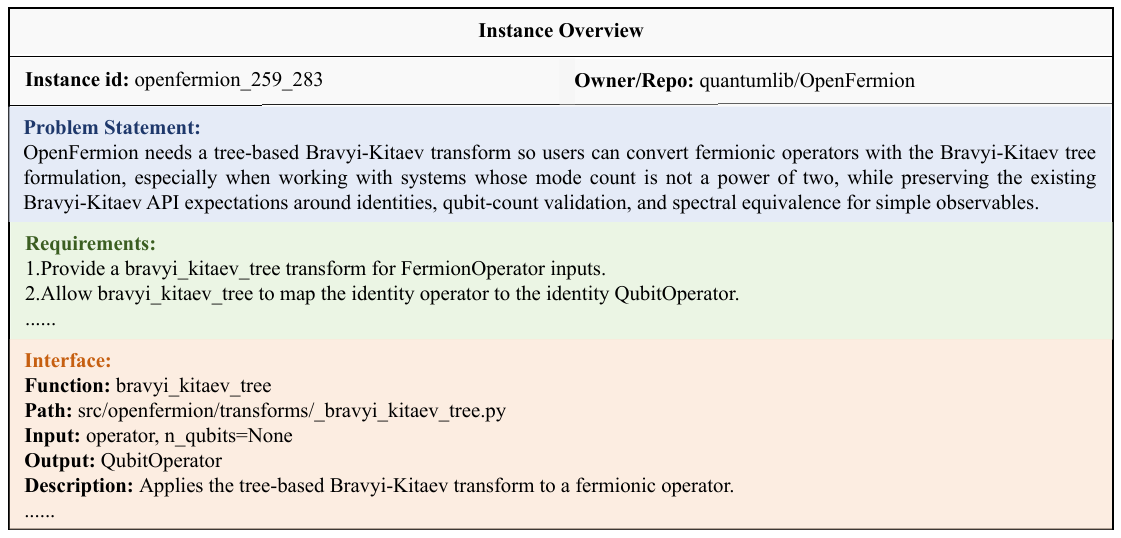}
\caption{Example instance overview in QFEA-Bench.}
\Description{Example OpenFermion instance with repository metadata, a problem statement, numbered requirements, and an expected public function interface.}
\label{fig:qfea-instance-overview}
\end{figure}

\textbf{5) Execution-Based F2P/P2P Selection.}
Inside the Docker environment, we select two groups of executable tests for each retained pair. Fail-to-pass (F2P) tests are primarily selected from tests added or modified by the PR, since these tests encode the intended feature behavior. Pass-to-pass (P2P) tests are manually selected from existing tests related to the changed functionality, prioritizing those in the same test files or directories as the F2P tests. These tests serve as local regression checks and must pass on both the base and patched commits.
We use pytest-item selectors and retain only reliably executable tests. A selector is admitted as F2P only if it fails on the base commit and passes on the patched commit; a selector is admitted as P2P only if it passes on both commits. We exclude 9 pairs for execution, test-validation, task--patch alignment, or task-quality and scope issues. The resulting benchmark contains 117 instances with 623 F2P and 994 P2P pytest selectors.

\textbf{6) Task Specification Extraction.}
Finally, we assemble the agent-accessible task context, including the task specification provided to agent systems. Feature-implementation tasks are sensitive to interface ambiguity: an agent system may implement the intended quantum functionality while failing to match the public interface expected by the repository. Such mismatches can lead to misleading evaluation outcomes, because the patch may address the high-level feature while failing the executable tests that encode the expected repository interface. To reduce ambiguity, we manually prepare each task specification from the corresponding issue and pull request, following the specification-oriented design of SWE-bench Pro~\cite{deng2025swebenchpro}.  Problem statements are based primarily on issue descriptions, while requirements and interface specifications are supplemented using PR discussions and implementation signatures. As illustrated in Figure~\ref{fig:qfea-instance-overview}, each task presents the problem statement, requirements, and interface information to agent systems. The problem statement describes the user-visible feature request and its repository context; the requirements field enumerates the observable behaviors and quantum-domain constraints that the patch must satisfy; and the interface field specifies the public implementation surface expected by the tests. These fields provide only the necessary task specification: they are not complete API documents and do not expose answer-bearing artifacts such as the implementation strategy or golden patch.

Quantum specificity describes the extent to which a task requires quantum-domain reasoning. It is a task-level property, assessed independently of agent performance. Three authors independently annotate all 117 tasks using two levels. A medium instance requires quantum-domain context but its core implementation is mainly engineering-oriented, such as circuit-wrapper compatibility or quantum-kernel parameter binding. A strong instance requires correctness with respect to quantum, physical, or quantum-chemical semantics, such as fermion-to-qubit mappings or Hamiltonian representations. The quantum specificity annotations achieve a Fleiss' kappa of 0.81, indicating strong agreement on specificity labels. After resolving disagreements, the benchmark contains 49 strong and 68 medium instances.

\subsection{Characteristics of QFEA-Bench}
\label{sec:qfea-characteristics}

QFEA-Bench contains 117 executable benchmark instances from 11 open-source quantum application repositories, spanning a broad range of quantum application domains. Major sources include Qiskit Nature (49 instances), Qiskit Machine Learning (24), and OpenFermion (12), with the remaining instances drawn from 8 other repositories.

Table~\ref{tab:qfea-instance-stats} compares four benchmarks. QFEA-Bench is built from real feature requests and their merged pull requests in 11 open-source quantum repositories. Compared with QuanBench's function-level quantum programming tasks, it evaluates feature implementation in the original repository context. Agents must locate relevant code, coordinate changes across files, and integrate new functionality with existing interfaces and quantum representations. In terms of patch size, QFEA-Bench is comparable to mainstream repository-level benchmarks: its median patch touches 4 files, matching SWE-bench Pro, and changes 204 lines, compared with 94 in Pro and 7 in Verified. Explicit requirements and interface entries define the expected behavior, while 623 F2P and 994 P2P tests check new functionality and preservation of existing behavior. QFEA-Bench thus extends quantum code evaluation to repository integration, testing whether agents can preserve quantum semantics across components while implementing new features.

\begin{table}[!t]
\caption{Benchmark comparison. Task, solution, and test counts are medians. Solution sizes count reference-program files and lines for QuanBench, and changed non-test files and line additions/deletions for repo-level benchmarks. Dashes denote unavailable or inapplicable fields.}
\label{tab:qfea-instance-stats}
 
\centering
\scriptsize
\setlength{\tabcolsep}{2pt}
\begin{tabular*}{\columnwidth}{@{\extracolsep{\fill}} c l c c c c}
\hline
\textbf{Component} & \textbf{Metric} & \textbf{SWE-bench Pro}~\cite{deng2025swebenchpro} & \textbf{SWE-bench Verified}~\cite{openai2024swebenchverified} & \textbf{QuanBench}~\cite{guo2025quanbench} & \textbf{QFEA-Bench} \\
\hline
\multirow{2}{*}{\textbf{Dataset}} & Features / Total & 316/731 & 68/500 & --/44 & 117/117 \\
 & Task Level & Repo-level & Repo-level & Function-level & Repo-level \\
\hline
\multirow{3}{*}{\textbf{Task}} & Statement (words) & 165 & 143 & 23 & 52 \\
 & \# Requirements & 6 & -- & -- & 6 \\
 & \# Interfaces & 1 & -- & -- & 4 \\
\hline
\multirow{2}{*}{\textbf{Solution}} & \# Files & 4 & 1 & 1 & 4 \\
 & \# Lines & 94 & 7 & 14 & 204 \\
\hline
\multirow{2}{*}{\textbf{Tests}} & \# Fail-to-Pass & 3 & 1 & -- & 3 \\
 & \# Pass-to-Pass & 0 & 50.5 & -- & 6 \\
\hline
\end{tabular*}
\normalsize
\end{table}

\section{Experimental Design}
\label{sec:experimental-design}

This section describes the LLMs, the evaluated agent systems, the agent-accessible task context, the evaluation metrics, and the research questions.

\subsection{Large Language Models and Configuration}
\label{sec:llm-configuration}

We evaluate five LLMs---GPT-5.5, Gemini-3-Flash, GLM-5.2, DeepSeek-v4-Pro, and DeepSeek-v4-Flash---through APIs including OpenRouter and the DeepSeek API. We use temperature 0.0 and an output limit of 16,384 tokens, and disable thinking where configured. We perform up to three independent agent runs per instance--configuration pair, stopping as soon as a run fails to resolve the instance. An instance is considered resolved only if all three runs succeed. Each submitted patch is validated in three separate evaluator executions. Other sampling parameters follow the saved provider configuration.

\subsection{Agent Systems}

Following the LLM-based repo-level coding-system setting described in Section~\ref{sec:repo-level-coding-agents}, our evaluation focuses on agent systems that actively select or discover task-relevant repository context. Following agent choices in recent repo-level coding benchmarks~\cite{zan2025multiswebench,zhang2025swebenchlive,zhou2026featurebench}, we evaluate three systems that cover two repo-level coding paradigms: Mini-SWE-Agent and OpenHands as interactive tool-use agents, and AutoCodeRover as a search-based localization-and-patch-generation system. We exclude Agentless because its localization, repair, and validation stages are primarily optimized for automated program repair rather than implementing new quantum features with explicit interface requirements. The evaluated agent systems are configured as follows.
\begin{list}{$\bullet$}{%
    \setlength{\leftmargin}{1.0em}
    \setlength{\labelwidth}{0.6em}
    \setlength{\labelsep}{0.3em}
    \setlength{\itemsep}{0pt}
    \setlength{\topsep}{2pt}
    \setlength{\parsep}{0pt}
}
    \item \textbf{Mini-SWE-Agent~\cite{lieret2025minisweagent}}: Mini-SWE-Agent is a minimal repo-level agent system that uses the shell interaction history as its working context. It exposes only one \texttt{bash} tool, through which the model inspects files, edits code, runs tests, and submits the final patch.
    \item \textbf{OpenHands~\cite{wang2024openhands}}: OpenHands provides an interactive repository environment with a relatively complete tool set. In our configuration, its tools cover the workflow from file editing (\texttt{file\_editor}), to command execution (\texttt{terminal}), to progress tracking, reasoning, and submission (\texttt{task\_tracker}, \texttt{think}, and \texttt{finish}).
    \item \textbf{AutoCodeRover~\cite{zhang2024autocoderover}}: AutoCodeRover uses a structured workflow that combines code localization, context retrieval, and patch generation to build repository-level code changes.
\end{list}

\subsection{Agent-Accessible Task Context}

Each agent system receives the same agent-accessible task context for every instance: a task specification, a base-version repository checkout, and an agent-accessible Docker environment, while evaluator-only materials remain hidden. As described in Section~\ref{sec:qfea-construction}, the task specification contains the problem statement, requirements, and interface information, while the repository and Docker environment provide the codebase and executable workspace for implementing the feature. Agents can inspect and run existing tests in the base repository, including those selected as P2P tests, but are not told which tests belong to the evaluator-selected P2P set.

We then translate this context into the prompt used by each agent system. Rather than using a monolithic prompt, we construct the prompt from an execution module and a task module. The task module is shared across agent systems and encodes the feature request. The execution module is distilled from each agent system's official recommended prompt and captures the system-level workflow for operating in the repository environment and submitting a solution. For each run, we compose the corresponding execution module with the task module to form the final prompt. This design provides consistent task information while preserving each agent's native workflow.

\subsection{Evaluation Metrics}

We report \textbf{Submitted (\%)}, the percentage of benchmark instances for which an agent completes a patch submission. A run may be non-submitted when it exceeds the step limit or repeatedly issues the same command. Our primary effectiveness metric is \textbf{Resolved (\%)}, the percentage of instances for which all three independent agent runs succeed. A run succeeds only if its submitted patch applies successfully and passes all selected F2P and P2P tests in three separate validation executions. Because unresolved submissions may still pass part of the selected tests, we also report test-case-level \textbf{F2P (\%)} and \textbf{P2P (\%)} pass rates. F2P and P2P pass rates use all selected tests as the denominator, including tests from instances without a valid submission. We further report two efficiency metrics: \textbf{Avg. Steps (\#)}, which measures the mean number of assistant turns before submission or termination; and \textbf{Avg. Tokens (\#)}, which measures the mean number of model input and output tokens consumed by a trajectory. Token averages include estimated usage for four OpenHands--Gemini workflows.

\subsection{Research Questions}

Our evaluation is organized around RQ1--RQ4.
\begin{list}{}{%
    \setlength{\leftmargin}{0pt}
    \setlength{\labelwidth}{0pt}
    \setlength{\labelsep}{0pt}
    \setlength{\itemsep}{0pt}
    \setlength{\topsep}{2pt}
    \setlength{\parsep}{0pt}
}
    \item \textbf{RQ1:} What is the current capability of LLM-based agent systems for repo-level quantum feature implementation?
    \item \textbf{RQ2:} How do quantum specificity and patch size relate to task solvability?
    \item \textbf{RQ3:} Which quantum feature instances are hardest to resolve, and what quantum-specific constraints do they require?
    \item \textbf{RQ4:} Why do agents fail, and which failures depend on quantum semantics?
\end{list}

\definecolor{tablerowgray}{HTML}{EFEFEF}
\definecolor{rowmaxfill}{HTML}{96D3A7}
\definecolor{rqsummarybar}{HTML}{4A4A4A}
\definecolor{rqsummarybg}{HTML}{F0F0F0}
\definecolor{rqsummaryborder}{HTML}{C8C8C8}
\definecolor{rqheatlow}{HTML}{F3FAF6}
\definecolor{rqheatmidlow}{HTML}{DCEFE4}
\definecolor{rqheatmid}{HTML}{BFE4CB}
\definecolor{rqheatmidhigh}{HTML}{9AD7AD}
\definecolor{rqheathigh}{HTML}{76C98F}
\newcommand{\rqanswerbox}[2]{%
\par\medskip
\noindent
\begingroup
\setlength{\fboxsep}{0pt}%
\setlength{\fboxrule}{0.35pt}%
\setlength{\arrayrulewidth}{2.2pt}%
\arrayrulecolor{rqsummarybar}%
\fcolorbox{rqsummaryborder}{rqsummarybg}{%
\begin{tabular}{|@{\hspace{0.55em}}p{\dimexpr\columnwidth-2\fboxrule-\arrayrulewidth-1.1em\relax}@{\hspace{0.55em}}}
\rule{0pt}{1.15em}\textbf{#1 Summary:}\enspace #2\strut
\end{tabular}}%
\arrayrulecolor{black}%
\endgroup
\par\medskip
}
\newcommand{\rqtwocell}[2]{\begin{tabular}{@{}c@{}}#1\\[-0.24em](#2)\end{tabular}}
\newcommand{\rqspeclabel}{\makebox[1.85em][c]{\rotatebox[origin=c]{90}{\textbf{Q-Specificity}}}}

\section{Evaluation Results}
\label{sec:evaluation-results}

\suppressfloats[t]
\begin{table}[t]
\caption{Overall capability and efficiency under 100- and 30-step budgets on QFEA-Bench. Green cells mark the best value for each reported metric within an agent and step budget (highest rates; fewest steps and tokens); best resolved rates are also bold. Dashes indicate unavailable AutoCodeRover step counts. $^{\dagger}$AutoCodeRover 30-step token entries reuse 100-step totals.}
\label{tab:overall-results}
\centering
\scriptsize
\setlength{\tabcolsep}{2pt}
\renewcommand{\arraystretch}{1.18}
\resizebox{\columnwidth}{!}{%
\begin{tabular}{ll*{6}{c}@{\hspace{0.5em}}*{6}{c}}
\toprule
\multirow{2}{*}{\textbf{Agent}} & \multirow{2}{*}{\textbf{LLM}} & \multicolumn{6}{c}{\textbf{100 Steps}} & \multicolumn{6}{c}{\textbf{30 Steps}} \\
\cmidrule(lr){3-8}\cmidrule(lr){9-14}
 &  & \textbf{\% Sub.} & \textbf{\% Res.} & \textbf{\% F2P} & \textbf{\% P2P} & \textbf{\# Steps} & \textbf{\# Tokens} & \textbf{\% Sub.} & \textbf{\% Res.} & \textbf{\% F2P} & \textbf{\% P2P} & \textbf{\# Steps} & \textbf{\# Tokens} \\
\midrule
\multirow{5}{*}{\textbf{Mini-SWE-Agent}} & \cellcolor{tablerowgray}GPT-5.5 & \cellcolor{rowmaxfill}100.0\% & \cellcolor{rowmaxfill}\textbf{59.0\%} & \cellcolor{rowmaxfill}72.9\% & \cellcolor{rowmaxfill}99.2\% & \cellcolor{rowmaxfill}16.52 & \cellcolor{rowmaxfill}382,495 & \cellcolor{rowmaxfill}98.3\% & \cellcolor{rowmaxfill}\textbf{59.0\%} & \cellcolor{rowmaxfill}71.6\% & \cellcolor{rowmaxfill}98.2\% & \cellcolor{rowmaxfill}16.44 & \cellcolor{tablerowgray}378,333 \\
 & GLM-5.2 & 96.6\% & 50.4\% & 63.4\% & 96.7\% & 36.63 & 1,029,958 & 53.0\% & 32.5\% & 32.3\% & 44.4\% & 24.40 & 428,808 \\
 & \cellcolor{tablerowgray}Gemini-3-Flash & \cellcolor{tablerowgray}93.2\% & \cellcolor{tablerowgray}42.7\% & \cellcolor{tablerowgray}53.1\% & \cellcolor{tablerowgray}83.8\% & \cellcolor{tablerowgray}31.28 & \cellcolor{tablerowgray}666,957 & \cellcolor{tablerowgray}61.5\% & \cellcolor{tablerowgray}26.5\% & \cellcolor{tablerowgray}38.4\% & \cellcolor{tablerowgray}59.0\% & \cellcolor{tablerowgray}24.22 & \cellcolor{rowmaxfill}370,145 \\
 & DeepSeek-v4-Pro & 92.3\% & 45.3\% & 56.0\% & 93.4\% & 44.75 & 1,676,041 & 34.2\% & 23.9\% & 17.8\% & 27.0\% & 27.77 & 665,817 \\
 & \cellcolor{tablerowgray}DeepSeek-v4-Flash & \cellcolor{tablerowgray}94.0\% & \cellcolor{tablerowgray}43.6\% & \cellcolor{tablerowgray}55.7\% & \cellcolor{tablerowgray}93.4\% & \cellcolor{tablerowgray}44.68 & \cellcolor{tablerowgray}1,603,573 & \cellcolor{tablerowgray}29.9\% & \cellcolor{tablerowgray}22.2\% & \cellcolor{tablerowgray}18.0\% & \cellcolor{tablerowgray}28.0\% & \cellcolor{tablerowgray}28.23 & \cellcolor{tablerowgray}649,797 \\
\midrule
\multirow{5}{*}{\textbf{OpenHands}} & GPT-5.5 & \cellcolor{rowmaxfill}100.0\% & \cellcolor{rowmaxfill}\textbf{53.0\%} & \cellcolor{rowmaxfill}65.8\% & 99.0\% & \cellcolor{rowmaxfill}15.06 & \cellcolor{rowmaxfill}436,185 & \cellcolor{rowmaxfill}99.1\% & \cellcolor{rowmaxfill}\textbf{52.1\%} & \cellcolor{rowmaxfill}63.9\% & \cellcolor{rowmaxfill}97.8\% & \cellcolor{rowmaxfill}15.04 & \cellcolor{rowmaxfill}435,184 \\
 & \cellcolor{tablerowgray}GLM-5.2 & \cellcolor{tablerowgray}87.2\% & \cellcolor{tablerowgray}47.0\% & \cellcolor{tablerowgray}61.6\% & \cellcolor{tablerowgray}85.9\% & \cellcolor{tablerowgray}52.06 & \cellcolor{tablerowgray}2,716,353 & \cellcolor{tablerowgray}28.2\% & \cellcolor{tablerowgray}20.5\% & \cellcolor{tablerowgray}17.0\% & \cellcolor{tablerowgray}24.1\% & \cellcolor{tablerowgray}27.91 & \cellcolor{tablerowgray}866,219 \\
 & Gemini-3-Flash & 93.2\% & 41.0\% & 50.4\% & 87.8\% & 22.72 & 749,451 & 82.9\% & 36.8\% & 45.1\% & 79.2\% & 19.36 & 575,350 \\
 & \cellcolor{tablerowgray}DeepSeek-v4-Pro & \cellcolor{rowmaxfill}100.0\% & \cellcolor{tablerowgray}44.4\% & \cellcolor{tablerowgray}61.3\% & \cellcolor{rowmaxfill}99.4\% & \cellcolor{tablerowgray}43.79 & \cellcolor{tablerowgray}2,094,040 & \cellcolor{tablerowgray}25.6\% & \cellcolor{tablerowgray}17.1\% & \cellcolor{tablerowgray}13.3\% & \cellcolor{tablerowgray}22.0\% & \cellcolor{tablerowgray}28.61 & \cellcolor{tablerowgray}972,093 \\
 & DeepSeek-v4-Flash & 97.4\% & 40.2\% & 59.1\% & 97.0\% & 49.09 & 2,512,065 & 13.7\% & 10.3\% & 7.9\% & 13.0\% & 29.19 & 1,023,923 \\
\midrule
\multirow{5}{*}{\textbf{AutoCodeRover}} & \cellcolor{tablerowgray}GPT-5.5 & \cellcolor{rowmaxfill}100.0\% & \cellcolor{rowmaxfill}\textbf{28.2\%} & \cellcolor{rowmaxfill}35.3\% & \cellcolor{rowmaxfill}82.2\% & \cellcolor{tablerowgray}-- & \cellcolor{rowmaxfill}102,691 & \cellcolor{rowmaxfill}99.1\% & \cellcolor{rowmaxfill}\textbf{28.2\%} & \cellcolor{rowmaxfill}35.3\% & \cellcolor{rowmaxfill}81.0\% & \cellcolor{tablerowgray}-- & \cellcolor{rowmaxfill}102,691$^{\dagger}$ \\
 & GLM-5.2 & 92.3\% & 13.7\% & 12.4\% & 63.7\% & -- & 140,809 & 86.3\% & 13.7\% & 12.4\% & 61.8\% & -- & 140,809$^{\dagger}$ \\
 & \cellcolor{tablerowgray}Gemini-3-Flash & \cellcolor{tablerowgray}97.4\% & \cellcolor{tablerowgray}20.5\% & \cellcolor{tablerowgray}18.1\% & \cellcolor{tablerowgray}70.0\% & \cellcolor{tablerowgray}-- & \cellcolor{tablerowgray}278,801 & \cellcolor{tablerowgray}88.0\% & \cellcolor{tablerowgray}20.5\% & \cellcolor{tablerowgray}15.9\% & \cellcolor{tablerowgray}64.5\% & \cellcolor{tablerowgray}-- & \cellcolor{tablerowgray}278,801$^{\dagger}$ \\
 & DeepSeek-v4-Pro & 98.3\% & 13.7\% & 17.3\% & 58.6\% & -- & 181,551 & 92.3\% & 13.7\% & 17.3\% & 57.6\% & -- & 181,551$^{\dagger}$ \\
 & \cellcolor{tablerowgray}DeepSeek-v4-Flash & \cellcolor{tablerowgray}99.1\% & \cellcolor{tablerowgray}13.7\% & \cellcolor{tablerowgray}12.5\% & \cellcolor{tablerowgray}62.0\% & \cellcolor{tablerowgray}-- & \cellcolor{tablerowgray}126,527 & \cellcolor{tablerowgray}97.4\% & \cellcolor{tablerowgray}13.7\% & \cellcolor{tablerowgray}12.5\% & \cellcolor{tablerowgray}62.0\% & \cellcolor{tablerowgray}-- & \cellcolor{tablerowgray}126,527$^{\dagger}$ \\
\bottomrule
\end{tabular}
}
\renewcommand{\arraystretch}{1.0}
\end{table}

\subsection{RQ1: What is the current capability of LLM-based agent systems for repo-level quantum feature implementation?}

\begin{figure}[t]
\centering
\includegraphics[width=\columnwidth]{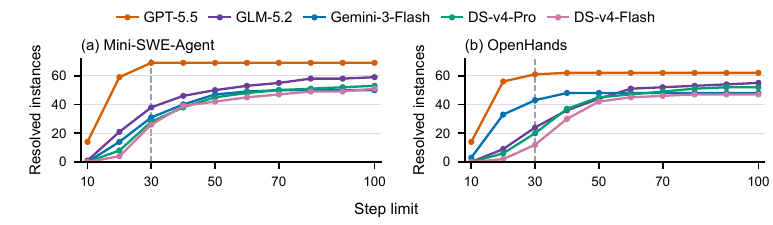}
\caption{Resolved instances by step limit for Mini-SWE-Agent and OpenHands.}
\Description{Two side-by-side line charts show resolved instance counts from 10 to 100 steps for five models under Mini-SWE-Agent and OpenHands. Each chart has a labeled vertical axis, and GPT-5.5 leads in both.}
\label{fig:rq1-agent-model-step-limit-sweep}
\end{figure}

\begin{figure*}[!t]
\centering
\includegraphics[width=\textwidth]{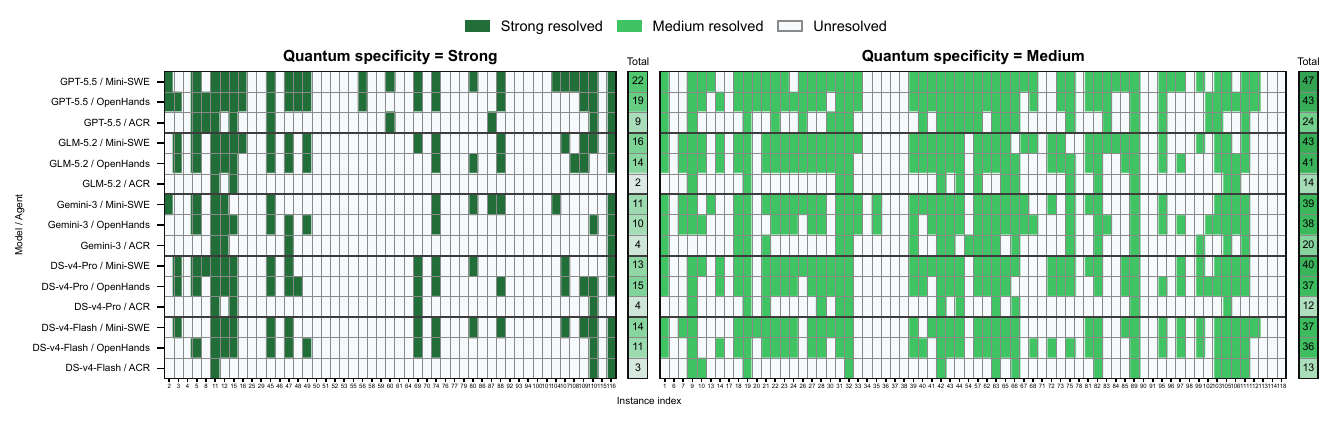}
\caption{Instance-level resolved patterns by quantum specificity.}
\Description{Matrix of 15 model--agent settings against 117 benchmark instances, split into strong- and medium-specificity groups. Cells distinguish resolved and unresolved instances, with totals for each setting.}
\label{fig:rq2-specificity-heatmap}
\end{figure*}

\noindent\textbf{Method:}
To answer RQ1, we evaluate 15 agent--LLM settings on all 117 QFEA-Bench instances. Table~\ref{tab:overall-results} reports Submitted, Resolved, F2P, and P2P rates, plus average steps for the interactive agents and average tokens under 100- and 30-step budgets.
To characterize model- and agent-level step sensitivity, Figure~\ref{fig:rq1-agent-model-step-limit-sweep} reports results for the 10 Mini-SWE-Agent and OpenHands settings under step caps from 10 to 100 using the same trajectories.
To examine instance-level resolved patterns, Figure~\ref{fig:rq2-specificity-heatmap} organizes the evaluated agent--LLM settings against QFEA-Bench instances, with total columns summarizing resolved counts within each specificity stratum.

\noindent\textbf{Results:} Table~\ref{tab:overall-results} shows that even with GPT-5.5, Mini-SWE-Agent and OpenHands resolve only 69/117 (59.0\%) and 62/117 (53.0\%) instances, respectively.

\noindent\textbf{1) Models differ in both resolved rate and step efficiency.} Holding the agent system fixed to Mini-SWE-Agent enables a model-level comparison. In terms of effectiveness, GPT-5.5 achieves the highest resolved count, solving 69 of 117 instances (59.0\%). GLM-5.2 follows with 59 instances (50.4\%), while DeepSeek-v4-Pro, Gemini-3-Flash, and DeepSeek-v4-Flash solve 53 (45.3\%), 50 (42.7\%), and 51 (43.6\%) instances, respectively. This yields a 19-instance difference between the strongest and weakest models under the same agent workflow, suggesting non-negligible model-level variation. In terms of efficiency, Figure~\ref{fig:rq1-agent-model-step-limit-sweep} shows that several Mini-SWE-Agent and OpenHands settings continue to gain resolved instances at larger caps. Within Mini-SWE-Agent, GPT-5.5 reaches its highest observed resolved count by 30 steps, while all four other models continue to gain resolved instances beyond this budget. We use GLM-5.2 for a closer comparison because it achieves the second-highest resolved count at 100 steps. At 100 steps, GLM-5.2 resolves 59 instances, close to GPT-5.5's 69; at 30 steps, however, it resolves only 38 instances, while GPT-5.5 has already reached its final count of 69. This suggests that some models require longer interaction trajectories to localize relevant code, implement the requested feature, and validate the patch; under tighter step budgets, this slower progress translates into lower resolved rates. To characterize the difference in trajectory length, we further compare tool use in the Mini-SWE-Agent trajectories of GPT-5.5 and GLM-5.2. GPT-5.5 uses fewer average steps (16.52 versus 36.63), while making more intensive use of repository tools: it makes 1.57 bash calls per assistant step on average, compared with 1.19 for GLM-5.2. In this comparison, denser tool use accompanies shorter trajectories, but the observation alone does not establish why the models differ in performance.

\noindent\textbf{2) Agent systems affect both effectiveness and efficiency.} The choice of coding system also has a clear impact on resolved rate. Mini-SWE-Agent and OpenHands, two ReAct-style~\cite{yao2023react} interactive repo-level coding systems, substantially outperform the more structured context-retrieval and patch-generation workflow used by AutoCodeRover. Even with the strongest evaluated model, AutoCodeRover reaches 33 resolved instances, far below Mini-SWE-Agent's 69 and OpenHands' 62 with GPT-5.5. The same pattern holds across the other evaluated models. This advantage may partly reflect that QFEA-Bench includes task types such as fermionic-operator-to-qubit transformation and Hamiltonian model construction, where correctness can be checked through iterative inspection of tests and nearby APIs.

Among interactive systems, however, higher interaction cost does not necessarily translate into higher effectiveness. For example, with GLM-5.2, Mini-SWE-Agent resolves more instances than OpenHands (59 vs. 55) while consuming less than half as many tokens per instance on average (1.03M vs. 2.72M). The trajectory structure may help explain this cost-effectiveness gap. For DeepSeek-v4-Pro, OpenHands performs 4.2 task-tracker updates and 2.0 think actions per instance on average, whereas Mini-SWE-Agent exposes a single bash channel for planning, inspection, editing, and testing. We further inspect 15 matched trajectory pairs, with each pair comparing Mini-SWE-Agent and OpenHands on the same instance and LLM setting; for each evaluated LLM setting, we sample three such pairs. Across these pairs, OpenHands often spends substantial interaction budget verifying whether the implementation satisfies its current interpretation of the task, instead of revisiting whether that interpretation matches the intended requirements. One possible explanation is that, as plans and validation feedback accumulate, OpenHands may place greater weight on recent trajectory context than on the original issue specification, potentially making requirement drift harder to detect and correct. Beyond resolved rate, Figure~\ref{fig:rq2-specificity-heatmap} shows that the higher interaction cost yields only a few additional solved instances: with DeepSeek-v4-Pro, the two systems share 46 of the 59 instances solved by either system, while OpenHands solves 6 instances missed by Mini-SWE-Agent and misses 7 instances solved by Mini-SWE-Agent. These results show that OpenHands' higher interaction cost does not consistently translate into higher resolved rates or broader solved-instance coverage than Mini-SWE-Agent.

\rqanswerbox{RQ1}{Even the best evaluated setting, Mini-SWE-Agent with GPT-5.5, resolves only \textbf{59.0\%} of instances, leaving substantial room for improvement. Under the 100-step budget, OpenHands resolves fewer instances than Mini-SWE-Agent across all five LLMs and consumes more tokens in all four settings with complete usage records, suggesting that more elaborate general-purpose agent workflows do not necessarily improve quantum feature implementation.}

\subsection{RQ2: How do quantum specificity and patch size relate to task solvability?}

\noindent\textbf{Method:}
Given that even the strongest setting leaves nearly half of QFEA-Bench unresolved, RQ2 examines whether the remaining difficulty is structured by task properties. We examine two broad axes. The first is quantum specificity, the task-level dependence on quantum-domain reasoning defined in Section~\ref{sec:qfea-bench}, with medium and strong labels. The second is \emph{patch size}, measured from the reference implementation. Using line and file counts as software-change measures~\cite{hassan2009faults,kamei2013jit}, we compute a composite size score:
\begin{equation}
    \operatorname{PatchSize}(i) =
    z(\log(1 + \ell_i)) + z(\log(1 + f_i)),
\end{equation}
where $\ell_i$ counts nonempty lines added or deleted within the designated reference implementation files, $f_i$ counts those files, and $z(\cdot)$ denotes z-score normalization over all 117 instances. We rank instances by $\operatorname{PatchSize}(i)$ and divide them into small, medium, and large patch groups. Table~\ref{tab:rq2-difficulty} crosses quantum specificity with patch size and reports resolved rates for all 15 agent--LLM settings under the 100-step budget.

To assess the association between quantum specificity and resolution, we fit a logistic regression to the 1,755 instance--configuration outcomes across all 117 instances, controlling for continuous patch size, $\log(1+n_i)$ with $n_i$ denoting the total F2P/P2P test count, and agent--LLM configuration fixed effects. We standardize continuous predictors and use instance-clustered robust standard errors to account for dependence across configurations.

\begin{table}[t]
\caption{Resolved/total (rate) by quantum specificity and patch size across all 15 agent--LLM settings. Each panel has quantum specificity rows M/S/All and patch-size columns Sm/Md/Lg/All. Darker green denotes higher rates. DS abbreviates DeepSeek.}
\label{tab:rq2-difficulty}
\centering
\scriptsize
\setlength{\arrayrulewidth}{0.4pt}
\setlength{\tabcolsep}{1.3pt}
\renewcommand{\arraystretch}{1.0}
\resizebox{\columnwidth}{!}{%
\begin{tabular}{@{}l|lcccc@{\hspace{0.7em}}lcccc@{\hspace{0.7em}}lcccc@{}}
\hline
\multirow{2}{*}{\textbf{LLM}} & \multicolumn{5}{c}{\textbf{Mini-SWE-Agent}} & \multicolumn{5}{c}{\textbf{OpenHands}} & \multicolumn{5}{c}{\textbf{AutoCodeRover}} \\
\cline{2-16}
 &  & \textbf{Sm} & \textbf{Md} & \textbf{Lg} & \textbf{All} &  & \textbf{Sm} & \textbf{Md} & \textbf{Lg} & \textbf{All} &  & \textbf{Sm} & \textbf{Md} & \textbf{Lg} & \textbf{All} \\
\hline
\multirow{3}{*}{GPT-5.5} & \textbf{M} & \rqtwocell{20/27}{74.1\%} & \rqtwocell{16/23}{69.6\%} & \rqtwocell{11/18}{61.1\%} & \cellcolor{rqheatmidhigh}\rqtwocell{47/68}{69.1\%} & \textbf{M} & \rqtwocell{24/27}{88.9\%} & \rqtwocell{13/23}{56.5\%} & \rqtwocell{6/18}{33.3\%} & \cellcolor{rqheatmidhigh}\rqtwocell{43/68}{63.2\%} & \textbf{M} & \rqtwocell{13/27}{48.1\%} & \rqtwocell{8/23}{34.8\%} & \rqtwocell{3/18}{16.7\%} & \cellcolor{rqheatmidlow}\rqtwocell{24/68}{35.3\%} \\
 & \textbf{S} & \rqtwocell{8/12}{66.7\%} & \rqtwocell{11/16}{68.8\%} & \rqtwocell{3/21}{14.3\%} & \cellcolor{rqheatmid}\rqtwocell{22/49}{44.9\%} & \textbf{S} & \rqtwocell{7/12}{58.3\%} & \rqtwocell{11/16}{68.8\%} & \rqtwocell{1/21}{4.8\%} & \cellcolor{rqheatmidlow}\rqtwocell{19/49}{38.8\%} & \textbf{S} & \rqtwocell{4/12}{33.3\%} & \rqtwocell{4/16}{25.0\%} & \rqtwocell{1/21}{4.8\%} & \cellcolor{rqheatlow}\rqtwocell{9/49}{18.4\%} \\
 & \textbf{All} & \cellcolor{rqheatmidhigh}\rqtwocell{28/39}{71.8\%} & \cellcolor{rqheatmidhigh}\rqtwocell{27/39}{69.2\%} & \cellcolor{rqheatmidlow}\rqtwocell{14/39}{35.9\%} & \rqtwocell{69/117}{59.0\%} & \textbf{All} & \cellcolor{rqheatmidhigh}\rqtwocell{31/39}{79.5\%} & \cellcolor{rqheatmidhigh}\rqtwocell{24/39}{61.5\%} & \cellcolor{rqheatlow}\rqtwocell{7/39}{17.9\%} & \rqtwocell{62/117}{53.0\%} & \textbf{All} & \cellcolor{rqheatmid}\rqtwocell{17/39}{43.6\%} & \cellcolor{rqheatmidlow}\rqtwocell{12/39}{30.8\%} & \cellcolor{rqheatlow}\rqtwocell{4/39}{10.3\%} & \rqtwocell{33/117}{28.2\%} \\
\hline
\multirow{3}{*}{GLM-5.2} & \textbf{M} & \rqtwocell{20/27}{74.1\%} & \rqtwocell{13/23}{56.5\%} & \rqtwocell{10/18}{55.6\%} & \cellcolor{rqheatmidhigh}\rqtwocell{43/68}{63.2\%} & \textbf{M} & \rqtwocell{23/27}{85.2\%} & \rqtwocell{12/23}{52.2\%} & \rqtwocell{6/18}{33.3\%} & \cellcolor{rqheatmidhigh}\rqtwocell{41/68}{60.3\%} & \textbf{M} & \rqtwocell{10/27}{37.0\%} & \rqtwocell{3/23}{13.0\%} & \rqtwocell{1/18}{5.6\%} & \cellcolor{rqheatmidlow}\rqtwocell{14/68}{20.6\%} \\
 & \textbf{S} & \rqtwocell{6/12}{50.0\%} & \rqtwocell{9/16}{56.2\%} & \rqtwocell{1/21}{4.8\%} & \cellcolor{rqheatmidlow}\rqtwocell{16/49}{32.7\%} & \textbf{S} & \rqtwocell{5/12}{41.7\%} & \rqtwocell{7/16}{43.8\%} & \rqtwocell{2/21}{9.5\%} & \cellcolor{rqheatmidlow}\rqtwocell{14/49}{28.6\%} & \textbf{S} & \rqtwocell{2/12}{16.7\%} & \rqtwocell{0/16}{0.0\%} & \rqtwocell{0/21}{0.0\%} & \cellcolor{rqheatlow}\rqtwocell{2/49}{4.1\%} \\
 & \textbf{All} & \cellcolor{rqheatmidhigh}\rqtwocell{26/39}{66.7\%} & \cellcolor{rqheatmid}\rqtwocell{22/39}{56.4\%} & \cellcolor{rqheatmidlow}\rqtwocell{11/39}{28.2\%} & \rqtwocell{59/117}{50.4\%} & \textbf{All} & \cellcolor{rqheatmidhigh}\rqtwocell{28/39}{71.8\%} & \cellcolor{rqheatmid}\rqtwocell{19/39}{48.7\%} & \cellcolor{rqheatmidlow}\rqtwocell{8/39}{20.5\%} & \rqtwocell{55/117}{47.0\%} & \textbf{All} & \cellcolor{rqheatmidlow}\rqtwocell{12/39}{30.8\%} & \cellcolor{rqheatlow}\rqtwocell{3/39}{7.7\%} & \cellcolor{rqheatlow}\rqtwocell{1/39}{2.6\%} & \rqtwocell{16/117}{13.7\%} \\
\hline
\multirow{3}{*}{Gemini-3-Flash} & \textbf{M} & \rqtwocell{22/27}{81.5\%} & \rqtwocell{11/23}{47.8\%} & \rqtwocell{6/18}{33.3\%} & \cellcolor{rqheatmid}\rqtwocell{39/68}{57.4\%} & \textbf{M} & \rqtwocell{21/27}{77.8\%} & \rqtwocell{9/23}{39.1\%} & \rqtwocell{8/18}{44.4\%} & \cellcolor{rqheatmid}\rqtwocell{38/68}{55.9\%} & \textbf{M} & \rqtwocell{15/27}{55.6\%} & \rqtwocell{3/23}{13.0\%} & \rqtwocell{2/18}{11.1\%} & \cellcolor{rqheatmidlow}\rqtwocell{20/68}{29.4\%} \\
 & \textbf{S} & \rqtwocell{4/12}{33.3\%} & \rqtwocell{5/16}{31.2\%} & \rqtwocell{2/21}{9.5\%} & \cellcolor{rqheatmidlow}\rqtwocell{11/49}{22.4\%} & \textbf{S} & \rqtwocell{4/12}{33.3\%} & \rqtwocell{6/16}{37.5\%} & \rqtwocell{0/21}{0.0\%} & \cellcolor{rqheatmidlow}\rqtwocell{10/49}{20.4\%} & \textbf{S} & \rqtwocell{3/12}{25.0\%} & \rqtwocell{1/16}{6.2\%} & \rqtwocell{0/21}{0.0\%} & \cellcolor{rqheatlow}\rqtwocell{4/49}{8.2\%} \\
 & \textbf{All} & \cellcolor{rqheatmidhigh}\rqtwocell{26/39}{66.7\%} & \cellcolor{rqheatmid}\rqtwocell{16/39}{41.0\%} & \cellcolor{rqheatmidlow}\rqtwocell{8/39}{20.5\%} & \rqtwocell{50/117}{42.7\%} & \textbf{All} & \cellcolor{rqheatmidhigh}\rqtwocell{25/39}{64.1\%} & \cellcolor{rqheatmidlow}\rqtwocell{15/39}{38.5\%} & \cellcolor{rqheatmidlow}\rqtwocell{8/39}{20.5\%} & \rqtwocell{48/117}{41.0\%} & \textbf{All} & \cellcolor{rqheatmid}\rqtwocell{18/39}{46.2\%} & \cellcolor{rqheatlow}\rqtwocell{4/39}{10.3\%} & \cellcolor{rqheatlow}\rqtwocell{2/39}{5.1\%} & \rqtwocell{24/117}{20.5\%} \\
\hline
\multirow{3}{*}{DS-v4-Pro} & \textbf{M} & \rqtwocell{21/27}{77.8\%} & \rqtwocell{12/23}{52.2\%} & \rqtwocell{7/18}{38.9\%} & \cellcolor{rqheatmid}\rqtwocell{40/68}{58.8\%} & \textbf{M} & \rqtwocell{22/27}{81.5\%} & \rqtwocell{9/23}{39.1\%} & \rqtwocell{6/18}{33.3\%} & \cellcolor{rqheatmid}\rqtwocell{37/68}{54.4\%} & \textbf{M} & \rqtwocell{9/27}{33.3\%} & \rqtwocell{2/23}{8.7\%} & \rqtwocell{1/18}{5.6\%} & \cellcolor{rqheatlow}\rqtwocell{12/68}{17.6\%} \\
 & \textbf{S} & \rqtwocell{5/12}{41.7\%} & \rqtwocell{6/16}{37.5\%} & \rqtwocell{2/21}{9.5\%} & \cellcolor{rqheatmidlow}\rqtwocell{13/49}{26.5\%} & \textbf{S} & \rqtwocell{7/12}{58.3\%} & \rqtwocell{7/16}{43.8\%} & \rqtwocell{1/21}{4.8\%} & \cellcolor{rqheatmidlow}\rqtwocell{15/49}{30.6\%} & \textbf{S} & \rqtwocell{2/12}{16.7\%} & \rqtwocell{2/16}{12.5\%} & \rqtwocell{0/21}{0.0\%} & \cellcolor{rqheatlow}\rqtwocell{4/49}{8.2\%} \\
 & \textbf{All} & \cellcolor{rqheatmidhigh}\rqtwocell{26/39}{66.7\%} & \cellcolor{rqheatmid}\rqtwocell{18/39}{46.2\%} & \cellcolor{rqheatmidlow}\rqtwocell{9/39}{23.1\%} & \rqtwocell{53/117}{45.3\%} & \textbf{All} & \cellcolor{rqheatmidhigh}\rqtwocell{29/39}{74.4\%} & \cellcolor{rqheatmid}\rqtwocell{16/39}{41.0\%} & \cellcolor{rqheatlow}\rqtwocell{7/39}{17.9\%} & \rqtwocell{52/117}{44.4\%} & \textbf{All} & \cellcolor{rqheatmidlow}\rqtwocell{11/39}{28.2\%} & \cellcolor{rqheatlow}\rqtwocell{4/39}{10.3\%} & \cellcolor{rqheatlow}\rqtwocell{1/39}{2.6\%} & \rqtwocell{16/117}{13.7\%} \\
\hline
\multirow{3}{*}{DS-v4-Flash} & \textbf{M} & \rqtwocell{21/27}{77.8\%} & \rqtwocell{10/23}{43.5\%} & \rqtwocell{6/18}{33.3\%} & \cellcolor{rqheatmid}\rqtwocell{37/68}{54.4\%} & \textbf{M} & \rqtwocell{22/27}{81.5\%} & \rqtwocell{9/23}{39.1\%} & \rqtwocell{5/18}{27.8\%} & \cellcolor{rqheatmid}\rqtwocell{36/68}{52.9\%} & \textbf{M} & \rqtwocell{9/27}{33.3\%} & \rqtwocell{2/23}{8.7\%} & \rqtwocell{2/18}{11.1\%} & \cellcolor{rqheatlow}\rqtwocell{13/68}{19.1\%} \\
 & \textbf{S} & \rqtwocell{6/12}{50.0\%} & \rqtwocell{6/16}{37.5\%} & \rqtwocell{2/21}{9.5\%} & \cellcolor{rqheatmidlow}\rqtwocell{14/49}{28.6\%} & \textbf{S} & \rqtwocell{4/12}{33.3\%} & \rqtwocell{7/16}{43.8\%} & \rqtwocell{0/21}{0.0\%} & \cellcolor{rqheatmidlow}\rqtwocell{11/49}{22.4\%} & \textbf{S} & \rqtwocell{2/12}{16.7\%} & \rqtwocell{1/16}{6.2\%} & \rqtwocell{0/21}{0.0\%} & \cellcolor{rqheatlow}\rqtwocell{3/49}{6.1\%} \\
 & \textbf{All} & \cellcolor{rqheatmidhigh}\rqtwocell{27/39}{69.2\%} & \cellcolor{rqheatmid}\rqtwocell{16/39}{41.0\%} & \cellcolor{rqheatmidlow}\rqtwocell{8/39}{20.5\%} & \rqtwocell{51/117}{43.6\%} & \textbf{All} & \cellcolor{rqheatmidhigh}\rqtwocell{26/39}{66.7\%} & \cellcolor{rqheatmid}\rqtwocell{16/39}{41.0\%} & \cellcolor{rqheatlow}\rqtwocell{5/39}{12.8\%} & \rqtwocell{47/117}{40.2\%} & \textbf{All} & \cellcolor{rqheatmidlow}\rqtwocell{11/39}{28.2\%} & \cellcolor{rqheatlow}\rqtwocell{3/39}{7.7\%} & \cellcolor{rqheatlow}\rqtwocell{2/39}{5.1\%} & \rqtwocell{16/117}{13.7\%} \\
\hline
\end{tabular}}
\end{table}

\noindent\textbf{Results:} Table~\ref{tab:rq2-difficulty} shows a consistent difference between the specificity groups across the evaluated systems: in all 15 settings, the overall resolved rate is lower for strong-specificity instances than for medium-specificity instances. For example, Mini-SWE-Agent with GPT-5.5 resolves 22/49 strong instances (44.9\%) versus 47/68 medium instances (69.1\%); the corresponding OpenHands rates are 19/49 (38.8\%) and 43/68 (63.2\%). Larger patches are also associated with lower overall resolution when small and large groups are compared across both specificity levels in each setting. The intersection remains particularly difficult across agent systems. In the Large--Strong cell, no setting resolves more than 3/21 instances (14.3\%), and six settings resolve none. Figure~\ref{fig:rq2-specificity-heatmap} further shows that 24 of the 49 strong-specificity instances (49.0\%) remain unresolved across all 15 agent--LLM settings, compared with 14 of the 68 medium-specificity instances (20.6\%). Thus, the strong-specificity group contains a substantially larger proportion of instances that none of the evaluated settings resolves. To control for patch size, test count, and agent--LLM configuration, we fit a logistic regression. The results show that strong-specificity instances still have lower resolution odds than medium-specificity instances (odds ratio $=0.34$, 95\% CI $[0.18, 0.64]$, $p=0.001$). Together, these results link task solvability to both patch size and quantum specificity, suggesting that implementation difficulty also involves satisfying quantum-domain requirements. In repository-level features, these requirements include preserving the physical meaning of quantum quantities across components, motivating QFEA-Bench's focus on cross-component quantum semantic preservation.

\rqanswerbox{RQ2}{Across all 15 settings, strong-specificity tasks have lower overall resolved rates than medium-specificity tasks, 
and larger patches are associated with lower overall resolution. Across all 117 instances, strong specificity remains associated with lower resolution odds after adjustment (\textbf{OR = 0.34}, $p=0.001$). The Large--Strong group is difficult: no setting resolves more than \textbf{3 of 21} instances (\textbf{14.3\%}).}

\subsection{RQ3: Which quantum feature instances are hardest to resolve, and what quantum-specific constraints do they require?}

\begin{figure}[t]
  \centering
  \includegraphics[width=\linewidth]{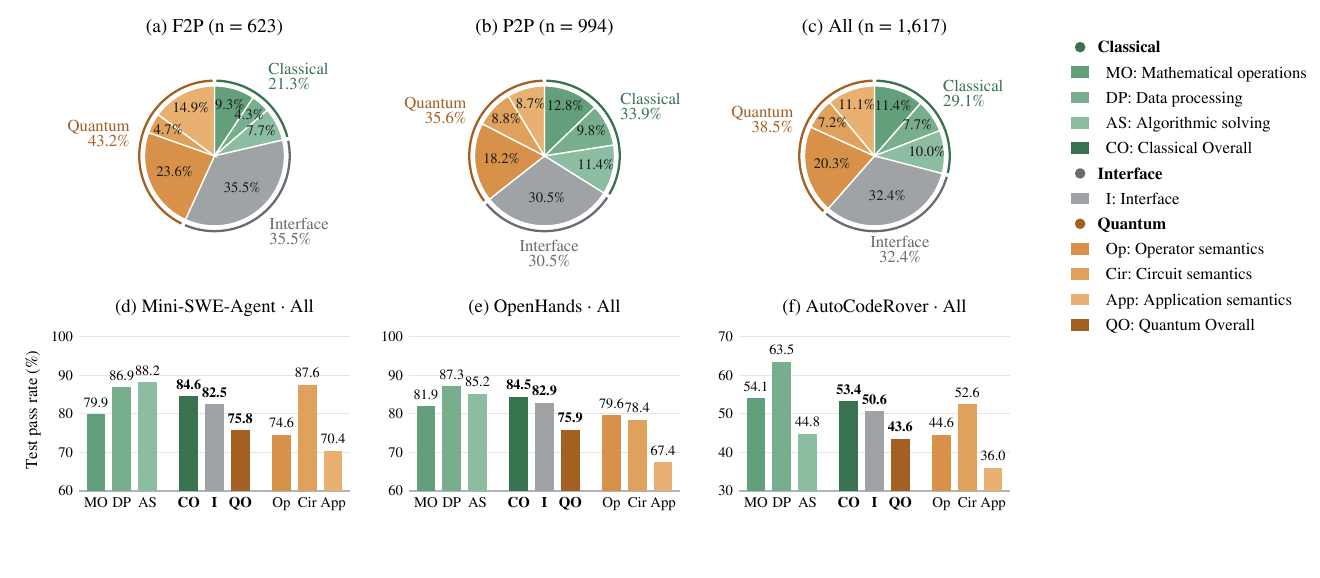}
  \caption{Constraint composition and pass rates. (a--c) F2P, P2P, and All test shares by subcategory (sectors) and main category (outer arcs). (d--f) F2P+P2P pass rates pooled across five LLMs per agent. Central bars: Classical Overall (CO), Interface (I), and Quantum Overall (QO); flanking bars: subcategories.}
  \label{fig:rq3-constraint-overview}
  \Description{Three pie charts show the seven constraint subcategories in 623 F2P, 994 P2P, and 1617 combined tests. Percentages inside each pie show the seven subcategory shares, while outer arcs label the three parent-category shares. One legend appears at the upper right. Below them, three bar charts show combined test pass rates for Mini-SWE-Agent, OpenHands, and AutoCodeRover with equal vertical spans and ten-percentage-point tick intervals. Each bar chart contains nine bars: three classical subcategories, the three central aggregate bars labeled CO for Classical Overall, I for Interface, and QO for Quantum Overall, then three quantum subcategories. Aggregate rates pool test outcomes rather than averaging subcategory percentages. The first two bar charts start at sixty percent and AutoCodeRover starts at thirty percent. Green shades identify classical semantics, gray identifies interface constraints, and orange shades identify quantum semantics.}
\end{figure}

\noindent\textbf{Method:}
RQ2 shows that lower resolved rates are associated with stronger quantum specificity and larger patches. To examine this difficulty in terms of feature requirements, RQ3 moves from task-level properties to the constraints checked by executable tests. A \emph{constraint label} describes the behavioral requirement that a test checks. We use the test case as the unit of constraint analysis: each selected test case counts as one constraint instance, allowing a task with multiple tests to span several constraint categories. We annotate all 1,617 selected test cases across the 117 instances (623 F2P and 994 P2P). We inspect the task context and source assertions of these annotated test cases at their patched repository revisions, assigning each test case one primary constraint label based on its assertions, independently of whether an agent passes the test. \emph{Classical semantics} covers Mathematical Operations, Data Processing, and Algorithmic Solving that do not require a quantum interpretation. \emph{Quantum semantics} covers Operator Semantics, Circuit Semantics, and Application Semantics, such as operator transformations, circuit behavior, and quantum-model outputs. \emph{Interface} covers public inputs, outputs, exceptions, and exposed representations. Using these labels, we count tests by constraint category and compute pass rates by pooling F2P and P2P results across five LLMs per agent, retaining all selected tests in the denominator. Figure~\ref{fig:rq3-constraint-overview} shows the constraint distribution and pass rates. This analysis identifies the most prevalent requirements and those with the lowest test pass rates. To connect these test-level patterns with complete-instance resolution, Table~\ref{tab:rq3-sample-resolution} compares the 70 instances with at least one quantum-semantic F2P test against the 47 without one across all 15 agent--LLM settings.

\noindent\textbf{Results:}
Figure~\ref{fig:rq3-constraint-overview} and Table~\ref{tab:rq3-sample-resolution} distinguish test-level performance from complete-task resolution. Across all selected tests, quantum semantics has the lowest pass rate for every agent: compared with classical semantics, the rates are 75.8\% versus 84.6\% for Mini-SWE-Agent, 75.9\% versus 84.5\% for OpenHands, and 43.6\% versus 53.4\% for AutoCodeRover. At the task level, instances with quantum-semantic F2P tests are less often resolved under every agent, with a pooled resolution rate of 27.0\% (284/1,050 instance--configuration outcomes), compared with 52.1\% (367/705) for instances without such tests. Moreover, 29/70 instances (41.4\%) in the former group remain unresolved across all 15 settings, compared with 9/47 (19.1\%) in the latter. Within quantum semantics, Application Semantics has the lowest pooled test pass rate for all three agents. Mini-SWE-Agent, for example, passes 87.6\% of circuit tests but 70.4\% of application tests. These results associate quantum-semantic feature requirements with lower complete-task resolution, while showing that difficulty varies across constraint subcategories.

\begin{table}[tb]
\caption{Resolution with and without quantum-semantic F2P tests. Rates are pooled over five LLMs per agent; the last column reports instances unresolved across all 15 agent--LLM settings.}
\label{tab:rq3-sample-resolution}
\centering
\footnotesize
\setlength{\tabcolsep}{2.5pt}
\renewcommand{\arraystretch}{1.1}
\begin{tabular}{@{}lccccc@{}}
\toprule
\multirow[c]{2}{*}{\textbf{Instance group}} & \multirow[c]{2}{*}{\textbf{Instances}} & \multicolumn{3}{c}{\textbf{Resolved (\%)}} & \multirow[c]{2}{*}{\shortstack{\textbf{Unresolved in}\\\textbf{all 15 settings}}} \\
\cmidrule(lr){3-5}
& & \textbf{Mini-SWE-Agent} & \textbf{OpenHands} & \textbf{AutoCodeRover} & \\
\midrule
With quantum-semantic F2P tests & 70 & 38.3 & 32.0 & 10.9 & 29/70 (41.4\%) \\
Without quantum-semantic F2P tests & 47 & 63.0 & 64.7 & 28.5 & 9/47 (19.1\%) \\
\bottomrule
\end{tabular}
\end{table}

To assess the robustness of this instance-level association, we estimate uncertainty in the resolution gap and repeat the comparison separately by F2P test count and patch size. The pooled gap is 25.0 percentage points (95\% instance-bootstrap confidence interval: 12.6--37.0).\footnote{We resample instances with replacement within each group 20,000 times, retaining outcomes from all 15 settings per instance. The 2.5th and 97.5th percentiles of the resulting resolution gaps define the 95\% confidence interval.} For every agent, instances with quantum-semantic F2P tests have lower resolution rates in every test-count group (1--2, 3--5, and 6+) and patch-size group (small, medium, and large). Excluding the largest repository, Qiskit Nature, also preserves the gap: 38.1\% versus 50.1\%. These checks reinforce the association between quantum-semantic requirements and lower task solvability across the examined groups.

\rqanswerbox{RQ3}{Instances with quantum-semantic F2P tests have lower pooled resolution (\textbf{27.0\% vs. 52.1\%}). Consistent with this task-level gap, quantum semantics has the lowest pooled test pass rates, with \textbf{Application Semantics} lowest within this category.}

\FloatBarrier
\subsection{RQ4: Why do agents fail, and which failures depend on quantum semantics?}

\noindent\textbf{Method:}
Building on the difficulty associated with quantum-semantic requirements in RQ3, we investigate the root causes of implementation failures across constraint categories. A \emph{root-cause label} describes the implementation defect responsible for an observed test failure. Constraint labels identify what a test checks; root-cause labels explain why the implementation fails that check. We examine all 38 instances unresolved across all 15 settings. Among their 684 selected tests, 280 distinct test cases have at least one observed failure, covering all 38 instances. Uncollected or unexecuted tests are not counted as observed failures. For each unresolved instance--configuration pair, we analyze the submitted patch from the first unsuccessful agent run. We inspect the task, test body, failure trace, and submitted patch to assign a root-cause label to each observed failed test case in that run. Each such test case contributes one test case--configuration failure observation; unexecuted runs contribute none. The same test case may receive different root-cause labels across configurations. Labeling each failure observation separately preserves this variation across configurations. For selected cases, we check the diagnosis by locally repairing the suspected defects in agent submissions and rerunning the unchanged tests to observe whether previously failing tests now pass, using reference implementation patches as controls. We classify the diagnosed defects into four root-cause categories: \emph{Contract implementation} is a mismatch between a component's specified interaction behavior and its implementation; \emph{Representation conversion} is a failure to preserve the intended meaning when translating between representations; \emph{Computational logic} is an error in the computational rule used to derive the required result; and \emph{State propagation} is a failure to carry updated program information to downstream operations that depend on it. We aggregate 1,907 observed test case--configuration failures across these 280 test cases by constraint and root cause; repeated evaluator executions do not add observations.
Three authors independently annotated the 1,907 failure observations, achieving a Fleiss' $\kappa$ of 0.79, and resolved disagreements through discussion. Table~\ref{tab:rq4-failure-modes} relates the final root-cause annotations to the existing constraint labels, reporting counts and percentages within each constraint category and subtype.

\begin{table*}[!b]
\caption{Root causes of 1,907 observed test case--configuration failures across 280 test cases from 38 unresolved instances. Cells show counts (row percentages); category rows aggregate indented subtypes. Green marks row maxima, including ties.}
\label{tab:rq4-failure-modes}
\centering
\scriptsize
\setlength{\tabcolsep}{2pt}
\renewcommand{\arraystretch}{1.2}
\begin{tabular*}{\textwidth}{@{\extracolsep{\fill}}l*{5}{c}@{}}
\toprule
\multirow[c]{2}{*}{\textbf{Constraint}} & \multicolumn{4}{c}{\textbf{Root cause}} & \multirow[c]{2}{*}{\textbf{Total}} \\
\cmidrule(lr){2-5}
 & \textbf{Contract} & \textbf{Representation} & \textbf{Computation} & \textbf{State} & \\
\midrule
\textbf{Classical Semantics} & \cellcolor{rowmaxfill}\textbf{310 (57.0\%)} & 30 (5.5\%) & 188 (34.6\%) & 16 (2.9\%) & 544 \\
\hspace{1em}Mathematical Operations & \cellcolor{rowmaxfill}\textbf{158 (64.0\%)} & 18 (7.3\%) & 71 (28.7\%) & 0 (0.0\%) & 247 \\
\hspace{1em}Data Processing & 27 (22.1\%) & 0 (0.0\%) & \cellcolor{rowmaxfill}\textbf{94 (77.0\%)} & 1 (0.8\%) & 122 \\
\hspace{1em}Algorithmic Solving & \cellcolor{rowmaxfill}\textbf{125 (71.4\%)} & 12 (6.9\%) & 23 (13.1\%) & 15 (8.6\%) & 175 \\
\addlinespace[3pt]
\textbf{Interface} & \cellcolor{rowmaxfill}\textbf{364 (76.2\%)} & 85 (17.8\%) & 11 (2.3\%) & 18 (3.8\%) & 478 \\
\addlinespace[3pt]
\textbf{Quantum Semantics} & \cellcolor{rowmaxfill}\textbf{372 (42.0\%)} & 277 (31.3\%) & 172 (19.4\%) & 64 (7.2\%) & 885 \\
\hspace{1em}Operator Semantics & \cellcolor{rowmaxfill}\textbf{230 (46.7\%)} & 172 (35.0\%) & 74 (15.0\%) & 16 (3.3\%) & 492 \\
\hspace{1em}Circuit Semantics & \cellcolor{rowmaxfill}\textbf{32 (47.8\%)} & 3 (4.5\%) & 25 (37.3\%) & 7 (10.4\%) & 67 \\
\hspace{1em}Application Semantics & \cellcolor{rowmaxfill}\textbf{110 (33.7\%)} & 102 (31.3\%) & 73 (22.4\%) & 41 (12.6\%) & 326 \\
\addlinespace[3pt]
\midrule
\textbf{All} & \cellcolor{rowmaxfill}\textbf{1046 (54.9\%)} & 392 (20.6\%) & 371 (19.5\%) & 98 (5.1\%) & 1907 \\
\bottomrule
\end{tabular*}
\Description{Root-cause counts and row percentages for observed failed test case--configuration pairs. Classical and Quantum Semantics have indented subtypes; Interface is a separate row. Columns report contract implementation, representation conversion, computational logic, state propagation, and total failure observations. Green shading identifies the largest counts within each row, including ties. The All row totals 1,907 failures.}
\end{table*}

\begin{samepage}
\noindent\textbf{Results:}
Table~\ref{tab:rq4-failure-modes} shows that contract implementation is the most frequent root cause across all three constraint categories, accounting for 57.0\% of classical-semantic, 76.2\% of interface, and 42.0\% of quantum-semantic failure observations. The audited implementations frequently omit required methods or return objects incompatible with their callers, preventing the requested behavior from being exercised correctly. This explains why contract defects affect semantic tests as well as interface tests: implementing a feature requires satisfying the repository's existing interaction contracts. Representation conversion is the second most frequent root cause among quantum-semantic failure observations (31.3\%), exceeding its share in classical semantics (5.5\%). The underlying defects concern how quantum objects are encoded and interpreted, including inconsistent operator ordering and register dimensions.

\end{samepage}

For 98 of the 280 test cases (35.0\%), the same test fails for different root causes across configurations. Within this audit, contract implementation is the leading cause for both Mini-SWE-Agent (46.2\%) and AutoCodeRover (74.7\%). For AutoCodeRover, it accounts for 91.0\% of Interface failures, consistent with its lower resolved rate in RQ1. Among the audited \emph{Application Semantics} failure observations, representation conversion accounts for 102/326 (31.3\%), second to contract implementation (110/326, 33.7\%). This subcategory also has the lowest test pass rates in RQ3.
These applications depend on translating quantum quantities between representations while preserving their physical meaning. The audited defects violate the basis, indexing, and normalization conventions needed to connect intermediate computations to the required application outputs. This provides a concrete explanation for part of the application-level difficulty observed in RQ3.

\begin{figure}[!t]
\centering
\includegraphics[width=\linewidth]{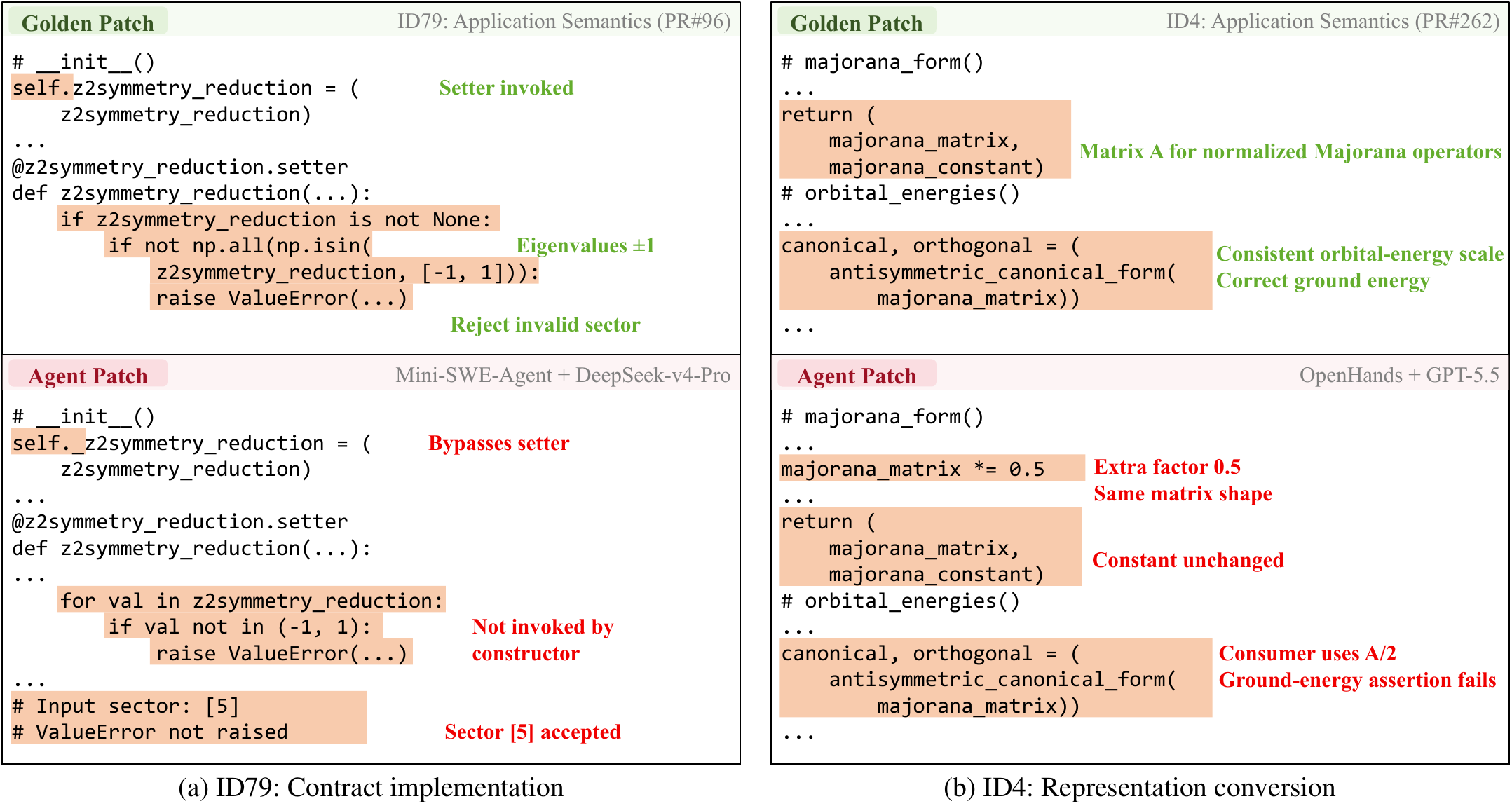}
\caption{Reference and agent code illustrating two root causes: (a) contract implementation in ID79; (b) representation conversion in ID4.}
\Description{Two case studies appear side by side. The left panel shows ID79: the reference constructor invokes the setter to restrict Z2 symmetry-sector values to minus one or plus one. Mini-SWE-Agent--DeepSeek-v4-Pro writes the private field directly, bypasses its own setter validation, and accepts the invalid sector [5]. The right panel shows ID4: OpenHands--GPT-5.5 introduces an extra factor of one half in the Majorana matrix without adjusting the downstream energy calculation. Both panels use green reference annotations, red agent annotations, and orange code highlights.}
\label{fig:rq4-contract-representation-cases}
\end{figure}

\noindent\textbf{Case studies:}
In ID79 (Figure~\ref{fig:rq4-contract-representation-cases}(a)), the requested \texttt{QubitConverter} supports $\mathbb{Z}_2$ symmetry tapering of a molecular Hamiltonian. Each sector entry specifies a symmetry eigenvalue and must therefore be $-1$ or $+1$. The reference constructor invokes the property setter to enforce this constraint. Mini-SWE-Agent--DeepSeek-v4-Pro implements the check in the setter but assigns the constructor argument directly to the private field, bypassing validation. The combined reduction-and-tapering test reaches its invalid-sector subtest and reports ``\texttt{ValueError not raised}'' for the constructor input $[5]$. This failure is labeled \emph{contract implementation}: the constructor accepts a value that cannot identify a physical symmetry sector, violating the converter's quantum-domain input contract.

ID4 (Figure~\ref{fig:rq4-contract-representation-cases}(b)) illustrates \emph{representation conversion}. The reference represents the Hamiltonian using normalized Majorana operators, a coefficient matrix $A$, and an additive constant $C$. OpenHands--GPT-5.5 multiplies $A$ by $0.5$ to accommodate unnormalized Majorana operators, but leaves the downstream energy computation on the original convention. That routine obtains nonnegative orbital energies from $A$ and computes the ground energy as $E_0=C-\frac12\sum_j\varepsilon_j$. Halving $A$ halves these orbital energies while leaving $C$ unchanged, altering both the excitation-energy scale and the ground-energy offset. The matrix remains real and antisymmetric, and the numerical computation completes, yet it describes different physical energies. In the recorded run, \texttt{test\_ground\_energy} returns approximately $-5.5153$ instead of $-9.4434$. A change in normalization is valid only when the corresponding operator basis and its consumers interpret the coefficients consistently.

Together, these cases illustrate two requirements for repo-level quantum features: enforcing quantum-domain contracts at component boundaries and preserving quantum semantics across representations. ID79 admits an invalid symmetry sector through one entry point, while ID4 applies inconsistent normalization across the Hamiltonian representation and its energy computation.

\rqanswerbox{RQ4}{Across \textbf{1,907 observed failures} in the audited hard cases, \textbf{contract implementation} is the most frequent root cause in all three constraint categories. \textbf{Representation conversion} is the second most frequent cause within quantum semantics (\textbf{31.3\%}) and Application Semantics (\textbf{31.3\%}). These findings highlight challenges in satisfying repository contracts and preserving quantum semantics.}

\section{Future Work}
\label{sec:future-work}

Future work will focus on preserving quantum semantics across repository components during feature implementation. First, agents could maintain consistency in basis, indexing, and normalization conventions by retaining them in memory with links to the relevant repository code. Second, agents could verify that representation conversions preserve the intended operators and physical quantities using tools that check semantic equivalence. Third, semantic violations detected by these checks could inform revision plans that trace affected components and guide patch changes and regression testing. We will evaluate whether these approaches reduce semantic defects and improve feature completion under matched budgets.

\section{Threats to Validity}
\label{sec:threats}

\noindent\textbf{Internal Validity.} Manual decisions may bias pair validation, quantum specificity labels, test-constraint classification, and failure-mode analysis. Three authors independently annotated pair validity, quantum specificity, and RQ4 root causes, achieving Fleiss' kappa values of 0.85, 0.81, and 0.79, respectively, and resolved disagreements through discussion. In RQ2, the association between quantum specificity and resolution may reflect differences in patch size, test count, or agent--LLM configuration; we mitigate this concern through regression adjustment, after which the association remains. In RQ3, differences in task composition may affect the resolution gap; the gap persists within patch-size and test-count groups, while instance-level bootstrapping quantifies its uncertainty. Finally, randomness in LLM inference may affect evaluation outcomes; we set the model temperature to 0.0 and perform up to three independent agent runs per instance--configuration pair. Quantum-software execution may also produce probabilistic outcomes, so each submitted patch must pass three validation executions. 

\noindent\textbf{External Validity.} QFEA-Bench covers 11 open-source quantum repositories, so its findings may not generalize to closed-source or industrial settings. To broaden coverage, we select application-oriented repositories across multiple quantum ecosystems. Repository imbalance may limit the generalizability of the RQ3 association; the resolution gap persists after excluding the largest repository, reducing concern that it is driven by a single source. Our results are also limited to the studied agents and LLMs; we therefore include representative agent systems and both open-source and closed-source models across different capability levels.

\noindent\textbf{Construct Validity.} A potential threat to construct validity is whether QFEA-Bench's metrics adequately measure repository-level quantum feature implementation. To mitigate this, we use Resolved Rate as the primary metric, following widely accepted practice in code-generation benchmarks~\cite{hu2025sebenchmarks,miserendino2025swelancer,zan2025multiswebench,yang2024swebenchmultimodal,zan2024swebenchjava,zhang2025swebenchlive}. To provide finer-grained diagnostic evidence, we also report F2P and P2P pass rates, which provide a more detailed view beyond the binary resolved metric~\cite{chen2025featbench,feng2026longclibench,zou2026phoenixbench,zhang2026mpcpatchbench}. PR-derived requirements and interface specifications may reduce code-localization and design effort. We provide them to reduce specification ambiguity and mismatches with test-expected interfaces, motivated by ablation findings in SWE-bench Pro and FeatureBench~\cite{deng2025swebenchpro,zhou2026featurebench}. 

\section{Conclusion}
\label{sec:conclusion}

We presented QFEA-Bench, comprising 117 tasks from 11 repositories, on which the best of 15 agent--LLM settings resolves 59.0\% of instances. This capability gap varies with both patch size and quantum specificity, pointing to the importance of the quantum requirements within each task. Across all 117 instances, quantum-semantic tests have the lowest pooled F2P+P2P pass rates across agents, and instances with quantum-semantic F2P tests are resolved less often (27.0\% versus 52.1\%). Then, we annotated the root causes of 1,907 failure observations from the 38 instances unresolved across all settings and found that contract implementation was the most frequent cause across all three constraint categories. Representation conversion ranked second within quantum semantics and Application Semantics (31.3\% in each). Together with the case studies, these findings highlight the challenge of satisfying repository contracts while preserving the physical meaning of quantum quantities across components and representations during feature implementation.

\bibliographystyle{ACM-Reference-Format}
\bibliography{references}

\end{document}